\documentclass[preprint,12pt,authoryear]{elsarticle}

\usepackage{graphicx}
\usepackage{booktabs}
\usepackage{amsmath}
\usepackage{amssymb}
\usepackage{fontspec}
\usepackage{xcolor}
\usepackage{lineno}
\usepackage{hyperref}

\newfontfamily\hangulfont{NanumGothic.ttf}[Path=./fonts/, BoldFont=NanumGothicBold.ttf]
\newcommand{\kr}[1]{{\hangulfont #1}}
\hypersetup{colorlinks=true, allcolors=black}
\usepackage{etoolbox}
\AtBeginEnvironment{table}{\linespread{1.15}\selectfont}
\AtBeginEnvironment{figure}{\linespread{1.15}\selectfont}

\journal{Speech Communication}

\begin{document}

\begin{frontmatter}

\title{Pretraining Objective, Not Input Representation, Shapes Item-Level Severity Classification of Korean Articulation Disorders from Few Speakers}

\author[bd]{Aditi}
\author[bd]{Yeoreum Jung\corref{cor1}}
\ead{summer@braindeck.net}
\cortext[cor1]{Corresponding author.}
\affiliation[bd]{organization={Braindeck Inc.},
            city={Seoul},
            country={Republic of Korea}}

\begin{abstract}
Clinical speech corpora rarely include more than a few dozen speakers, so automatic assessment of speech sound disorders depends on what a model brings from pretraining. Prior comparisons change the classifier, data split or label together with the representation. We hold all three fixed on 16,214 items from 52 Korean speakers tested with the Urimal Test of Articulation and Phonology (U-TAP), change only the representation, and detect high-error productions (item-level PCC~$\leq 50$). The pretraining objective, more than the input representation, shapes performance. A mel-spectrogram network trained from scratch and an AudioSet spectrogram transformer reach AUC 0.76--0.79, self-supervised encoders 0.87--0.90 even from their best layer, and speech-recognition encoders 0.94--0.96. In three matched pairs, Korean speech-recognition training of the same self-supervised checkpoint raises best-layer AUC by 0.05--0.07. The ranking holds within each hospital, within each speaker, on held-out participants, after fine-tuning and with 5 to 41 training participants. Target identity alone reaches 0.73 and the audio adds 0.22; on targets withheld from training, AUC falls to 0.71--0.79 with the same ranking. On participants unseen by both systems, a small classifier on a frozen speech-recognition encoder reaches numerically higher AUC than a clinically fine-tuned Jamo-level recognizer (0.86--0.89 vs.\ 0.82), significantly so for one encoder. Grad-CAM evidence that the spectrogram network attends to aspiration noise disappears with out-of-fold models and occlusion.
\end{abstract}

\begin{keyword}
Speech sound disorders \sep Korean speech \sep Pretrained speech representations \sep Pretraining objective \sep Mel-spectrogram \sep Explainable AI
\end{keyword}

\end{frontmatter}

\section{Introduction}
\label{sec:intro}

Picture-naming tests turn a patient's speech into a severity score that guides treatment. In the Urimal Test of Articulation and Phonology (U-TAP), widely used in Korean clinical practice \citep{kim2020utap2}, a clinician transcribes each production and scores it by Percent Consonants Correct (PCC) \citep{shriberg1982pcc}. A speaker who says \kr{타지} for \kr{바지} (\emph{pants}) gets one of two target consonants right, and the item scores 50. Pretrained speech models have started to automate this work. Self-supervised wav2vec~2.0 features outperform conventional acoustic features for dysarthria detection \citep{javanmardi2023wav2vec}, a fine-tuned XLS-R model transcribes Korean children's disordered productions in close agreement with human annotators \citep{ahn2024automatic}, and in our previous work a Jamo-level recognizer fine-tuned on clinical U-TAP recordings transcribed what patients produced and named each error with a rule-based phonological taxonomy \citep{ADITI2027102041}.

Spectrogram models remain attractive for this task because the mel-spectrogram keeps the time--frequency surface on which clinicians read stop bursts, aspiration noise and formant transitions; a BiLSTM over spectrogram features, for instance, outperformed classical classifiers in detecting Parkinson's disease from voice \citep{quamar2025voice}. The same property makes them hard to train on clinical data. A network that learns from raw spectrograms must discover phonetic structure on its own, from the few dozen speakers a clinical corpus typically holds. Pretrained encoders arrive with that structure partly learned, but what they learned depends on their objective: sound events for the Audio Spectrogram Transformer (AST) \citep{gong2021ast}, self-supervised learning on unlabeled speech for XLS-R and HuBERT \citep{babu2022xlsr,hsu2021hubert}, and transcription for Whisper \citep{radford2023whisper}. Published comparisons cannot separate these objectives, because they change the classifier, the data split or the label together with the representation and rarely ask how many speakers a model needs.

This leaves a clinic with a small corpus two open questions. The first is which pretraining objective yields a reliable severity classifier from a few dozen speakers. The second is whether a classifier is needed at all, since a clinically fine-tuned recognizer produces transcripts that can be scored for PCC directly. Such a recognizer is expensive to build, since ours needed 17,020 clinical utterances with Jamo-level transcriptions \citep{ADITI2027102041}, while a classifier needs only an item-level severity label and a public checkpoint.

We answer both questions with a controlled comparison on 16,214 U-TAP items from 52 Korean speakers at two hospitals. Items, label, participant-grouped folds and classifier recipe stay fixed while the representation climbs a ladder of pretraining objectives: none (a mel-spectrogram CNN--BiLSTM trained from scratch), audio events (AST), self-supervised speech (XLS-R, HuBERT, WavLM) and speech recognition (a Korean ASR-fine-tuned wav2vec~2.0 and three Whisper encoders). The severity label comes from human transcriptions of what each participant produced, so no ASR system shapes it, and it is defined per item: it marks high-error productions, not a patient's overall severity. Because public encoders differ in data and size as well as objective, we add three matched pairs in which the same self-supervised checkpoint is compared with and without Korean speech-recognition training, and we compare every encoder at its best layer as well as its final one. We test whether the resulting ranking survives within-site and within-speaker scoring, unseen participants and unseen target words, end-to-end fine-tuning and shrinking training sets, and we compare the best classifiers with our recognizer on participants that neither had seen. In contrast to our previous work, which transcribes each production, the classifiers here never see a phonetic transcription.

The pretraining objective, more than the input representation, shapes performance. Spectrogram models reach AUC 0.76--0.79, self-supervised encoders 0.87--0.90 from their best layer, and speech-recognition encoders 0.94--0.96, with little gain from model size; in matched pairs, Korean speech-recognition training of the same checkpoint adds 0.05--0.07. The ranking holds within each hospital and within each speaker, and the audio carries far more than the identity of the target word. We suggest that the advantage reflects the label: PCC counts consonants produced as the wrong phoneme, and speech-recognition training organizes the top layers of an encoder around phoneme identity, which is where our probes locate the advantage. Small classifiers on frozen speech-recognition encoders also reach numerically higher item-level AUC than the clinically fine-tuned recognizer, which remains the only route that names each error. Grad-CAM appears to show the spectrogram network attending to aspiration noise, but the effect disappears with out-of-fold models and occlusion.

For small clinical corpora scored by phoneme accuracy, what an encoder was trained to do matters more than whether it sees a spectrogram, and a public speech-recognition encoder is a strong default for screening. Our contributions are:

\begin{itemize}
    \item A controlled comparison of pretraining objectives for clinical severity classification, in which speech-recognition pretraining leads within each hospital, on unseen participants and after fine-tuning (Sections~\ref{sec:rep-results}, \ref{sec:within-site} and~\ref{sec:finetune}).
    \item Matched-checkpoint and best-layer comparisons that separate the training objective from model choice and layer choice, and within-speaker and target-aware controls that separate error detection from speaker severity and target difficulty (Sections~\ref{sec:layerwise} and~\ref{sec:controls}).
    \item Evidence that this advantage sits in the phonetically specialized top layers and does not shrink as training participants are added (Sections~\ref{sec:layerwise} and~\ref{sec:learning-curve}).
    \item To our knowledge, the first comparison of direct classification with a clinically fine-tuned transcription route on the same unseen speakers (Section~\ref{sec:asr-route}).
    \item A test of whether spectrogram saliency can be read clinically, with model-randomization, out-of-fold and occlusion checks (Section~\ref{sec:gradcam-results}).
\end{itemize}

\section{Related Work}
\label{sec:related}

\textbf{Deep learning for disordered speech.} \citet{javanmardi2023wav2vec} found that wav2vec~2.0 embeddings outperformed conventional acoustic features for dysarthria detection and severity classification, and \citet{javanmardi2024pretrained} extended this to other pre-trained models. At a much larger scale, \citet{venugopalan2023speech} trained intelligibility classifiers on 551,176 disordered speech samples from 468 speakers. \citet{xu2023dysarthria} tied a dysarthria classifier's predictions to four interpretable features through a bottleneck layer.

\textbf{Korean speech sound disorder assessment.} \citet{ahn2024automatic} fine-tuned wav2vec~2.0 XLS-R to transcribe Korean children's speech sound disorder (SSD) productions as pronounced and reached about 90\% agreement with human annotation on a 137-child, 73-word corpus. \citet{kim2025usefulness} validated a similar ASR model against speech-language pathologist transcriptions on two standardized Korean SSD assessments and found that its performance varied by phoneme and word characteristics. \citet{woodbridge2026automated} combined diarization with self-supervised learning to evaluate the pronunciation of Korean children aged 2 to 5 in recordings that also contain caregiver speech. \citet{yeo2022multilingual} compared intelligibility classification across English, Korean, and Tamil dysarthric speech, using voice-quality, pronunciation, and prosodic measurements to separate language-independent from language-dependent predictors.

\textbf{Layer analysis and spectrogram explainability.} \citet{pasad2021layer} showed that phonetic information in the self-supervised wav2vec~2.0 model peaks in intermediate layers and that ASR fine-tuning reorganizes the top layers toward phonetic content, a pattern we test directly for severity prediction (Section~\ref{sec:layerwise}). \citet{senatori2025explainable} applied Grad-CAM to mel-spectrogram CNNs for musical instrument classification. Rather than rely on visual inspection, we test Grad-CAM against a clinical taxonomy of phonological errors with a permutation test, and check the result with a model-randomization test \citep{adebayo2018sanity}, out-of-fold models, and occlusion \citep{zeiler2014visualizing}.

\textbf{Relation to our previous work.} Our previous work \citep{ADITI2027102041} addressed a different problem on partly overlapping recordings: transcribing what a patient produced. A Wav2Vec2-large-XLSR model fine-tuned with CTC on 17,020 Jamo-annotated U-TAP1 utterances reached 4.88\% character error rate and 86.8\% UTAP1-PCC, 5.9 points above Whisper-large-v3, and a 61-rule taxonomy mapped each Jamo mismatch to a named phonological error; we reuse that taxonomy (Section~\ref{sec:gradcam}). Because that recognizer was trained on part of this corpus, it was excluded from feature extraction and labeling (Section~\ref{sec:vt-discovery}) and enters only as a reference route, scored on the participants it never saw (Section~\ref{sec:asr-route}). All encoders compared here are public checkpoints, none trained on any part of this corpus.

\section{Materials and Methods}

\begin{figure}[htbp]
\centering
\includegraphics[width=\textwidth]{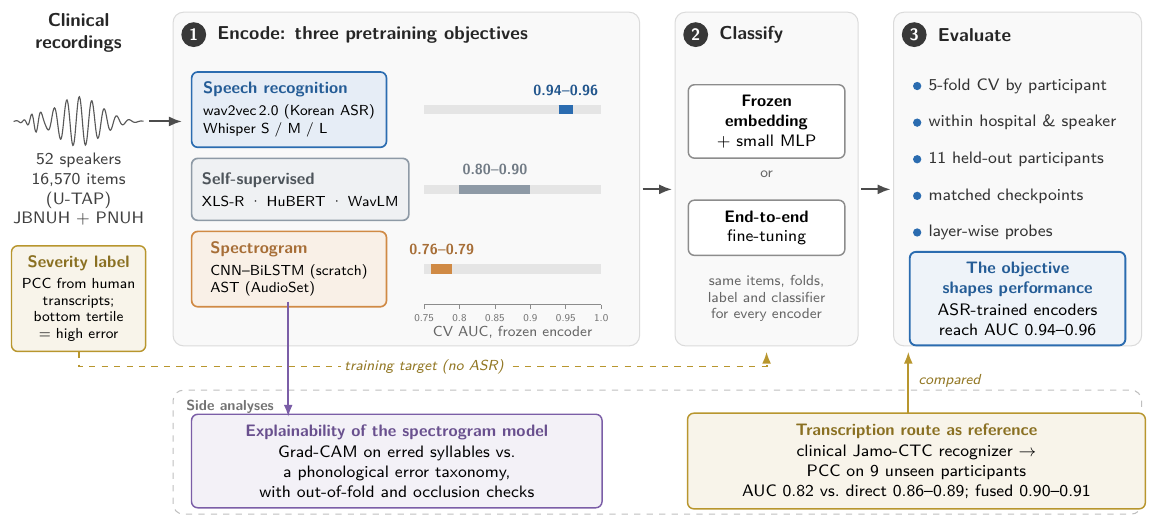}
\caption{Study overview. Audio from 52 participants at two hospitals is encoded by three families of representations: spectrogram models, self-supervised speech encoders, and speech-recognition encoders. Each feeds a severity classifier (a frozen embedding with an MLP, or end-to-end fine-tuning) trained on an ASR-free PCC label derived from human transcripts, and is evaluated with participant-grouped cross-validation, within-site and within-speaker scoring, a held-out set of 11 participants, matched checkpoints, and layer-wise probes. A clinically fine-tuned recognizer scored for PCC serves as a reference route on the 9 participants it never saw, and the mel-spectrogram model is examined with Grad-CAM. AUC ranges are cross-validated values for frozen encoders (Section~\ref{sec:rep-results}).}
\label{fig:pipeline}
\end{figure}

We compare representations that differ in pretraining objective while holding everything else fixed: the items, the severity label, the participant-grouped folds and the classifier recipe (Figure~\ref{fig:pipeline}). The design has three parts. A severity label computed from human transcriptions keeps every ASR system out of the ground truth (Section~\ref{sec:vt-discovery}); a ladder of representations, from no pretraining to speech-recognition pretraining, feeds one classifier recipe (Sections~\ref{sec:representations} and~\ref{sec:models}); and a participant-level evaluation tests whether the resulting ranking survives changes of site, split, adaptation and training-set size (Sections~\ref{sec:validation} and~\ref{sec:supplementary-methods}). Our clinically fine-tuned recognizer \citep{ADITI2027102041} enters only as a reference route, scored on participants it never saw, and the spectrogram network's saliency is tested against clinically named error categories (Section~\ref{sec:gradcam}).

\subsection{Participants and Recordings}

Recordings were drawn from U-TAP and U-TAP2 administrations across two hospitals: (i) Jeonbuk National University Hospital (JBNUH), comprising 30 adult and 14 pediatric participants, and (ii) Pusan National University Hospital (PNUH), comprising 8 participants. In total the corpus comprised 52 participants and 16,570 scoreable word- and sentence-level items (11,501 word-level, 5,069 sentence-level; Table~\ref{tab:dataset}). The two sources differ sharply in severity: PNUH participants were more severely impaired and contributed about eight times as many items each as JBNUH participants, a difference that matters for the cross-institution results (Section~\ref{sec:cross-institution}). Word-level stimuli were drawn from the standard U-TAP1/U-TAP2 30-item word lists; sentence-level stimuli from the standardized 16-sentence U-TAP list, scored on the bolded target words. All recordings were 16~kHz mono. After feature extraction, 16,214 items had valid features for every representation; all comparisons below use these items unless stated otherwise.

\begin{table}[htbp]
\centering
\caption{Dataset composition and severity by source and age group. Items per participant: median. Participant PCC: range of participant mean item-level PCC. High-error: items with PCC~$\leq 50$ (the classification target).}
\label{tab:dataset}
\footnotesize
\setlength{\tabcolsep}{4pt}
\begin{tabular}{@{}llrrrrr@{}}
\toprule
 & & & & Items per & Participant & High- \\
Source & Age group & $n$ & Items (word / sentence) & participant & PCC (\%) & error (\%) \\
\midrule
JBNUH & Adult & 30 & 4{,}688 (3{,}059 / 1{,}629) & 184 & 81.8--99.6 & 5.9 \\
JBNUH & Child & 14 & 2{,}224 (1{,}505 / 719) & 173.5 & 53.4--97.2 & 21.4 \\
PNUH  & Mixed & 8  & 9{,}658 (6{,}937 / 2{,}721) & 1{,}306.5 & 29.8--60.7 & 58.6 \\
\midrule
Total & & 52 & 16{,}570 (11{,}501 / 5{,}069) & 184 & 29.8--99.6 & 38.7 \\
\bottomrule
\end{tabular}
\end{table}

\subsection{Severity Label: Human-Transcribed Production Transcripts}
\label{sec:vt-discovery}

A label derived from any recognizer would carry that recognizer's errors and training data into the comparison, so the severity label had to come from human judgment. Each recording came with a plain-text file that we had first assumed to hold a fixed target. For the same item and participant, however, the text varied across repeated trials as genuine articulation variability would: four repetitions of \kr{바지} (\emph{pants}, item w1) by one adult were transcribed as \kr{타지}, \kr{바지}, \kr{바지}, and \kr{바질}. The files are human transcriptions of what the participant produced, which we call the voice transcript (VT); scoring such a transcription against the target is the basis of PCC and of its vowel counterpart, PVC \citep{shriberg1982pcc,shriberg1997pcc}.

A label from our Jamo-CTC recognizer \citep{ADITI2027102041}, trained on part of this corpus, would have been valid only on its 9 test-partition participants. The human VT allowed PCC and PVC to be computed with no ASR step, against the ground-truth (GT) target looked up in the U-TAP1/U-TAP2 word dictionaries and sentence-target list from the item number in each filename.

PCC and PVC were computed by phoneme-level alignment of GT against VT following \citet{shriberg1982pcc} and \citet{shriberg1997pcc}; sentence items were scored on the bolded target words only. Both strings were decomposed into Jamo (onset, vowel and coda of each Hangul syllable) and aligned in two steps: syllables by minimum edit distance, then the Jamo within each aligned syllable pair. Each target consonant counted once; a substitution or omission made it incorrect, and an inserted consonant had no target and did not change the count. The silent onset \kr{ㅇ} was not counted, and the coda \kr{ㅇ} (/ŋ/) was. Distortions cannot be scored, because the VT records a production as Hangul letters, so a distorted consonant transcribed as its target counts as correct. Both GT and VT use standard spelling, and no phonological-rule normalization was applied. Transcribers wrote correctly produced forms in standard spelling: of the 7,406 word items whose VT differed from the GT, none differed only by coda neutralization (for example \kr{꽃} written as \kr{꼳}), so such rules could not create spurious errors. Each item is labeled separately, so the label describes a production, not a speaker; a speaker's overall severity enters only through the participant-level analyses. Mean item-level PCC was 66.4\% (median 66.7\%, deciles 16.7--100\%). The classification target was the bottom tertile of item-level PCC (PCC~$\leq 50$, ``high-error''). Because most items contain only a few target consonants, PCC takes few distinct values, and 15.1\% of items score exactly 50 (for example, one of two consonants correct). The tertile cut-point therefore falls on a tie, and 38.7\% of items rather than a third are labeled high-error; the bottom quartile falls on the same value (Supplementary Section~S7).

\subsection{Input Representations}
\label{sec:representations}

The representations form a ladder of pretraining objectives: none, audio events, self-supervised speech and speech recognition. Each feeds the classifiers of Section~\ref{sec:models} unchanged, so a difference between two of them reflects what the encoder was trained to do.

\textbf{Log-mel spectrograms.} Each recording was converted to a 128-band mel power spectrogram with \texttt{librosa} \citep{mcfee2015librosa} (16~kHz, $n_{\mathrm{fft}}=2048$ samples $\approx$ 128~ms, hop 512 samples = 32~ms, 0--8~kHz) in decibels relative to the item's maximum. Each spectrogram was padded with its own floor value (silence, rather than zero) or truncated to 200 frames (6.4~s), which covered over 97\% of items without truncation, and rescaled as $(S_{\mathrm{dB}}+40)/40$. Examples are shown in Section~\ref{sec:gradcam-results}.

\textbf{Hand-crafted and embedding feature vector.} Three feature sets were concatenated into a 1,062-dimensional vector: Praat acoustic features (12-dimensional: jitter, shimmer, harmonics-to-noise ratio, intensity, and fundamental-frequency statistics) \citep{boersma2021praat}; MFCC statistics (26-dimensional: mean and standard deviation of 13 coefficients); and a 1024-dimensional wav2vec~2.0 embedding, the time-averaged final hidden layer of a public Korean checkpoint (\texttt{kresnik/wav2vec2-large-xlsr-korean}) \citep{kresnik2021wav2vec2korean}, an XLSR model \citep{conneau2021xlsr,baevski2020wav2vec} fine-tuned for Korean ASR on public speech data. This public checkpoint is distinct from our clinically fine-tuned Jamo-CTC recognizer \citep{ADITI2027102041}, which was trained on part of this corpus and was therefore not used as a feature extractor. None of the pretrained models in this study was trained on any part of this corpus, and none was used to transcribe it.

\textbf{Frozen pretrained encoders.} \label{sec:encoders} To separate the effect of pretraining from the effect of the pretraining objective, we extracted time-averaged embeddings from eight frozen encoders: (i) the Korean ASR-fine-tuned wav2vec~2.0 above; (ii) XLS-R 300M \citep{babu2022xlsr}, the same architecture family pretrained self-supervised on 128 languages with no ASR fine-tuning; (iii) HuBERT-large \citep{hsu2021hubert} and (iv) WavLM-large \citep{chen2022wavlm}, both self-supervised on English audio; (v--vii) the encoders of Whisper-small, Whisper-medium, and Whisper-large-v3 \citep{radford2023whisper}, trained for multilingual (including Korean) speech recognition, averaged only over frames covering the real audio since Whisper pads every input to 30~s; and (viii) AST \citep{gong2021ast}, a spectrogram transformer pretrained on AudioSet sound events \citep{gemmeke2017audioset}, using its pooled output. The final layer was used for the main comparison. For the wav2vec~2.0-family models, WavLM, and the two larger Whisper models we kept all hidden states, for layer-wise analysis, best-layer selection and the unweighted mean over layers.

\textbf{Matched checkpoints.} \label{sec:matched-methods} Public encoders differ in training data, size and architecture as well as objective. To compare objectives on a common starting point, we used three pairs of public checkpoints in which a self-supervised model and the same model after supervised Korean training share every weight at initialization: (a) XLSR-53 \citep{conneau2021xlsr}, the parent of the Korean ASR model above, which was fine-tuned from it with a syllable-level CTC objective on the Zeroth Korean corpus; (b) XLS-R 300M and \texttt{w11wo/wav2vec2-xls-r-300m-korean} \citep{w11wo2022xlsrkorean}, fine-tuned from it with the same objective on the same corpus; and (c) XLS-R 300M and \texttt{slplab/wav2vec2-xls-r-300m\_phone-mfa\_korean} \citep{slplab2022phone}, fine-tuned from it with a CTC objective over 45 Korean phones on 108~h of read speech. All hidden states were extracted and pooled exactly as above. The pairs hold the checkpoint fixed, but supervised training also exposes each model to Korean speech, so they test speech-recognition training rather than the objective alone; a parent continued on the same Korean audio without labels was not available.

\subsection{Severity Classification Models}
\label{sec:models}

A single classifier recipe is applied to every frozen representation, so a difference between two encoder rows of Table~\ref{tab:results} is a difference between representations.

\textbf{Feature-vector and embedding models.} A multilayer perceptron (MLP; one hidden layer of 256 units, dropout 0.2) was trained for 300 epochs with Adam (learning rate $10^{-3}$, weight decay $10^{-4}$, cosine schedule, batch 256) and class-weighted binary cross-entropy, on standardized inputs. The same recipe was applied, unchanged, to the combined feature vector and to each frozen encoder. On the combined vector we also trained logistic regression, a support vector machine (RBF kernel), a random forest (300 trees), and gradient boosting, with default hyperparameters.

\textbf{Mel-spectrogram CNN--BiLSTM.} Following the architecture family of \citet{quamar2025voice}, three convolutional blocks (Conv2D, BatchNorm, ReLU, MaxPool; 32/64/128 channels) fed a bidirectional LSTM \citep{graves2005bilstm} (128 hidden units), mean-pooled into a linear head. It was trained for 60 epochs with Adam (learning rate $10^{-3}$, weight decay $10^{-4}$, cosine schedule, batch 64) and class-weighted binary cross-entropy. Because an unregularized version overfit severely (training loss about 0.01), we added dropout (0.15 after convolutional blocks, 0.3 after the LSTM) and SpecAugment-style masking \citep{park2019specaugment} (two frequency masks of up to 16 bins and two time masks of up to 20 frames per example).

\textbf{Fusion.} An end-to-end fusion model concatenated the CNN--BiLSTM's pooled 256-dimensional representation with the 1,062-dimensional vector, followed by a two-layer MLP head, trained jointly.

\textbf{End-to-end fine-tuning.} To test whether the frozen-encoder gaps reflect the representations or only the absence of task adaptation, AST, XLS-R 300M, and the Korean ASR-fine-tuned wav2vec~2.0 were also fine-tuned end-to-end with a dropout-regularized linear head on the time-averaged final layer, under the same folds and held-out split. Hyperparameters were fixed in advance, with no tuning on any fold: 4 epochs, AdamW (encoder learning rate $3\times10^{-5}$ for the wav2vec~2.0-family models and $2\times10^{-5}$ for AST, head $10^{-3}$, weight decay 0.01), 10\% linear warm-up followed by linear decay, batch 16, bfloat16 mixed precision, class-weighted binary cross-entropy, and audio truncated to 8~s (fewer than 5\% of items). As usual for these models, the convolutional feature encoders of the wav2vec~2.0-family models stayed frozen.

\subsection{Evaluation Protocol and Statistics}
\label{sec:validation}

Items are clustered within participants, so every split, confidence interval and model comparison is drawn at the participant level. All models were evaluated with 5-fold participant-grouped cross-validation (\texttt{GroupKFold}), so no participant's items appeared in both training and validation. We report the AUC of the pooled out-of-fold predictions, with a 95\% confidence interval from a participant-level bootstrap (2,000 resamples of participants with replacement) \citep{efron1994bootstrap}. Differences between models were tested on the same out-of-fold predictions with a paired participant bootstrap of the AUC difference, which respects clustering and is the basis of every $p$-value we report for a model comparison. Item-level tests, which assume independent items, are used only for secondary results and are labeled as such. PNUH supplies 8 of 52 participants but 58\% of items and most high-error items, so pooled AUC partly reflects the severity difference between sources and between speakers. We therefore also report AUC within each source and within each speaker (Section~\ref{sec:controls-methods}).

Because cross-validation was used during model and feature selection, we also performed a single-use held-out evaluation: 11 of 52 participants (6 JBNUH adult, 3 JBNUH child, 2 PNUH; 3,922 items, 1,273 high-error). They were chosen by a fixed random seed, stratified by source and age group, after the classifier recipe and the combined feature vector had been fixed by cross-validation and before any held-out result was inspected. All later analyses, including the additional encoders, the layer choices and the controls below, used the same recipe with no hyperparameter tuned on held-out data, and every held-out result is reported. Models were retrained once on the remaining 41 participants (12,292 items) and evaluated once on the held-out participants. The 9 participants used for the transcription route (Section~\ref{sec:asr-route-methods}) form a pre-existing partition from our previous work, defined independently of this split.

\textbf{Paired learning curves.} Using the fixed dev/held-out split, both the combined-vector MLP and the CNN--BiLSTM were retrained on random subsamples of $N \in \{5,10,\dots,35,41\}$ dev participants (five subsamples per $N$, one at $N=41$), using identical subsamples for both models, and evaluated on the same 11 held-out participants.

\textbf{Layer-wise probes and layer selection.} For every hidden state of the eight encoders with stored layers, a standardized L2-regularized logistic-regression probe ($C=0.1$) was evaluated with the same cross-validation, measuring how linearly accessible the severity signal is at each depth. To compare encoders at their best layer without choosing the layer on the scored participants, the layer was selected inside each outer training fold, by the probe's AUC under an inner 4-fold participant-grouped cross-validation, and the MLP was then trained on that layer; for the held-out evaluation, the layer was chosen by the same probe cross-validation on the 41 development participants. Each encoder was thus evaluated with its final layer, its selected layer and the mean over all layers.

\textbf{Speaker and target controls.} \label{sec:controls-methods} \emph{Within-speaker AUC} asks whether a model separates a speaker's high-error items from the same speaker's other items, which neither speaker identity nor overall severity can do. For each participant with both classes, the AUC of the pooled out-of-fold predictions on that participant's items was computed (fold models never saw the participant) and averaged with equal participant weights; 95\% CIs and paired differences come from a bootstrap over participants. \emph{Target-aware classification} asks whether a model detects errors in the audio or learns which of the fixed U-TAP targets are often misproduced. With the same folds, label and MLP, we compared (A) target information only (a one-hot code of the 60 targets, plus counts of the target's onsets, vowels and codas, its syllable count and item type), (B) the audio embedding only, and (C) both. We also computed AUC within each target, averaged over targets, where target difficulty cannot help. Finally, for unseen-target validation, the 60 targets were split into 5 folds (stratified by word or sentence) and crossed with the 5 participant folds; each item was scored by a model trained only on other participants' productions of other targets (25 models per input), which rules out the target one-hot.

\textbf{Within-institution ranking.} To check that the representation ranking is not produced by differences between the two sources, the pooled out-of-fold predictions were re-scored separately on each institution's items, with participant-bootstrap CIs and paired differences. Because those fold models were trained on both sources, we also retrained every MLP within a single source, with 5-fold participant-grouped cross-validation on that source's participants only, so that no model could draw on between-source differences.

\textbf{Transcription route.} \label{sec:asr-route-methods} Our Jamo-CTC recognizer \citep{ADITI2027102041} was fine-tuned on the training and validation partitions of this corpus, so it could be evaluated only on the 9 test-partition participants (all JBNUH; 6 adult, 3 child; 1,244 items with valid features, 144 high-error). Each item was transcribed by the recognizer, and PCC was computed from the ASR transcript against the same GT target with the same alignment as the label. The resulting ASR-derived PCC, negated, served as the severity score of the transcription route, with no further training. The direct route used the out-of-fold predictions above, whose fold models had never seen the scored participant. Both were evaluated against the unchanged human-VT label on the same items, with participant-bootstrap CIs and paired differences. Decoding used the audio alone (check in Supplementary Section~S1). To test whether the two routes err on different items, we also fused them by averaging the percentile ranks of the two scores over the scored items, with equal weights and nothing fitted.

\subsection{Generalization and Secondary Analyses}
\label{sec:supplementary-methods}

\textbf{Cross-institution transfer.} The combined-vector MLP, the two larger Whisper encoder MLPs and the CNN--BiLSTM were trained on all participants of one source and tested on the other, with the global threshold fixed. The transfer was repeated with features z-scored within each source or each participant (features only, never labels). To test whether PNUH's eight-fold larger item count per participant inflated its performance, PNUH participants were subsampled to 180 items (the JBNUH median) and the MLP cross-validation was repeated five times.

\textbf{Secondary analyses.} Error complementarity, feature ablation, threshold sensitivity, subgroups, participant-level validity and calibration are described in Supplementary Section~S1 and reported in Sections~S5--S8.

\subsection{Explainability: Saliency versus Phonological Error Category}
\label{sec:gradcam}

The spectrogram network is kept partly because its decisions can be read on the same time--frequency surface clinicians inspect. We therefore test whether its saliency differs between clinically named error categories, and whether any difference survives standard sanity checks. Each phoneme-level substitution or omission in a word item was classified with the priority-ordered 61-rule phonological error taxonomy of \citet{ADITI2027102041}, which maps every Jamo mismatch to a clinically named error code by deterministic rule matching. Its codes were grouped into place (\emph{position\_change}), manner (\emph{manner\_change}), tenseness (\emph{tenseness\_change}), aspiration (\emph{aspiration\_change}), and consonant omission. Only single-error items were used. Grad-CAM \citep{selvaraju2017gradcam} maps were computed at the final convolutional block and upsampled to the $128\times200$ input grid.

\textbf{Localization.} Grad-CAM placed spuriously high saliency at the spectrogram's temporal edges, so edge frames and padded silence were trimmed. Saliency was localized to the erred syllable by dividing the active-speech region into equal parts, one per syllable; omissions have no produced phoneme and could not be localized (details in Supplementary Section~S1).

\textbf{Statistic and tests.} Saliency in each window was averaged within 8 equal-width mel bands (edges 0, 0.38, 0.76, 1.16, 1.71, 2.53, 3.74, 5.54, 8.0~kHz). The per-item statistic, high-frequency retention, was mean saliency in the top three bands (2.53--8~kHz) divided by that of the item's peak band. The primary analysis used all 2,930 localizable items (1,677 place, 682 manner, 486 tenseness, 85 aspiration), not a sample. For each category, the mean statistic was compared with a null from 10,000 label shuffles \citep{good2005permutation}, with Holm correction across the four categories \citep{holm1979simple}. Because items are clustered within participants (aspiration items came from 19 participants), we also report a participant-bootstrap CI for the difference between each category and all other items.

\textbf{Robustness.} The primary map was computed from a CNN--BiLSTM trained on all items, so the explained items were in its training set. We therefore repeated the analysis (i) with randomly initialized weights, a model-randomization sanity check under which a genuine learned effect should disappear \citep{adebayo2018sanity}; (ii) with five participant-grouped fold models, explaining each item with the model that never saw its participant; and (iii) with occlusion \citep{zeiler2014visualizing}, replacing Grad-CAM's band profile by the drop in the model's logit when each band is set to silence within the erred-syllable window, for both the all-data and the fold models.

\section{Results}

We first compare the representations (Section~\ref{sec:rep-results}) and test whether their ranking survives within-site scoring and training, end-to-end fine-tuning, layer pooling and smaller training sets (Sections~\ref{sec:within-site} to~\ref{sec:learning-curve}). We then compare the best classifiers with the transcription route (Section~\ref{sec:asr-route}), report transfer between institutions and secondary analyses (Sections~\ref{sec:cross-institution} and~\ref{sec:secondary}), and test the spectrogram model's saliency (Section~\ref{sec:gradcam-results}).

\subsection{Representation Comparison}
\label{sec:rep-results}

The pretraining objective split the representations into three tiers, and only encoders trained for speech recognition reached AUC 0.94 (Table~\ref{tab:results}; Supplementary Figure~S5). The mel-spectrogram CNN--BiLSTM reached 0.794 (95\% CI 0.753--0.832); on the full 16,570 items, regularization had raised it from 0.766 to 0.803. Read from the final layer, pretraining by itself did not help. AST, pretrained on AudioSet spectrograms, reached 0.762 and self-supervised XLS-R 0.804, neither better than the from-scratch network; from its best layer, XLS-R reached 0.881 (Section~\ref{sec:layerwise}). The two stronger self-supervised encoders, HuBERT (0.896) and WavLM (0.888), landed between the spectrogram models and the speech-recognition encoders. Every encoder trained for speech recognition was far ahead of the spectrogram network: the Korean ASR-fine-tuned wav2vec~2.0 reached 0.941 (0.908--0.958; difference from the CNN--BiLSTM $-0.147$, 95\% CI $-0.194$ to $-0.092$, paired bootstrap $p<0.001$), and the Whisper encoders 0.944 (small), 0.953 (medium), and 0.955 (large-v3). Encoder size bought little: the step from Whisper-small to large-v3 was 0.011 AUC, against a gap of about 0.15 between the speech-recognition and spectrogram families. The two larger Whisper encoders were the only representations to exceed the combined feature vector, by 0.012 and 0.014 ($p=0.001$). The held-out evaluation reproduced this ordering on 11 unseen participants (Whisper-large-v3 0.960, wav2vec~2.0 0.946, WavLM 0.889, XLS-R 0.782, AST 0.704), with wide intervals.

On the combined vector, the SVM (0.943) and the MLP (0.941) were tied, ahead of random forest, gradient boosting and logistic regression, and adding the spectrogram branch in a fusion model gave no gain (0.943; Supplementary Section~S2).

\begin{table}[htbp]
\centering
\caption{Only speech-recognition encoders reach AUC 0.94. Item-level severity classification by representation (16,214 items, 52 participants). CV: pooled out-of-fold AUC under 5-fold participant-grouped cross-validation, with 95\% participant-bootstrap CI. $\Delta$: paired participant-bootstrap difference from the MLP on the combined wav2vec~2.0 + Praat + MFCC vector; $p<0.001$ unless marked ($^{a}p=0.001$; $^{b}p=0.96$; $^{c}p=0.29$). Held-out: trained once on 41 participants, tested once on 11 (CIs in Supplementary Table~S1). Encoders (for Whisper, the encoder only) are frozen and pooled from the final layer, with an identical MLP; best-layer results are in Section~\ref{sec:layerwise}. Bold: best per column.}
\label{tab:results}
\footnotesize
\setlength{\tabcolsep}{4pt}
\begin{tabular}{@{}llll@{}}
\toprule
Representation & CV AUC [95\% CI] & $\Delta$ [95\% CI] & Held-out \\
\midrule
\multicolumn{4}{@{}l}{\emph{No pretraining}} \\
\quad Log-mel CNN--BiLSTM & 0.794 [0.753, 0.832] & $-0.147$ [$-0.194$, $-0.092$] & 0.785 \\
\multicolumn{4}{@{}l}{\emph{Audio events (AudioSet)}} \\
\quad AST & 0.762 [0.707, 0.808] & $-0.179$ [$-0.230$, $-0.126$] & 0.704 \\
\multicolumn{4}{@{}l}{\emph{Self-supervised speech}} \\
\quad XLS-R 300M & 0.804 [0.766, 0.840] & $-0.137$ [$-0.174$, $-0.086$] & 0.782 \\
\quad HuBERT-large & 0.896 [0.870, 0.916] & $-0.045$ [$-0.061$, $-0.027$] & 0.894 \\
\quad WavLM-large & 0.888 [0.863, 0.908] & $-0.053$ [$-0.070$, $-0.029$]$^{a}$ & 0.889 \\
\multicolumn{4}{@{}l}{\emph{Speech recognition}} \\
\quad wav2vec~2.0 (Korean ASR) & 0.941 [0.908, 0.958] & $+0.000$ [$-0.002$, $+0.003$]$^{b}$ & 0.946 \\
\quad Whisper-small & 0.944 [0.915, 0.959] & $+0.003$ [$-0.002$, $+0.011$]$^{c}$ & 0.944 \\
\quad Whisper-medium & 0.953 [0.926, 0.967] & $+0.012$ [$+0.007$, $+0.022$]$^{a}$ & 0.952 \\
\quad Whisper-large-v3 & \textbf{0.955} [0.925, 0.969] & $+0.014$ [$+0.007$, $+0.023$]$^{a}$ & \textbf{0.960} \\
\midrule
Combined vector (MLP) & 0.941 [0.906, 0.959] & -- & 0.945 \\
\bottomrule
\end{tabular}
\end{table}

\subsection{Ranking Within Each Institution}
\label{sec:within-site}

The ranking of representations held within each institution (Table~\ref{tab:within-site}, \emph{Re-scored} columns), so it is not produced by the between-source differences that inflate the pooled AUCs (Section~\ref{sec:cross-institution}). Within JBNUH (44 participants, 10.9\% high-error items) all AUCs were lower, yet the order was the same as in the pooled analysis. AST was below the from-scratch CNN--BiLSTM (0.625 vs.\ 0.692), XLS-R level with it (0.712), HuBERT and WavLM above it (0.761 and 0.780), and the speech-recognition encoders well above it (0.794--0.840; differences $+0.102$ to $+0.148$, all $p=0.001$). Within PNUH the same order held, with a larger spread (CNN--BiLSTM 0.654, Whisper-large-v3 0.971).

\begin{table}[htbp]
\centering
\caption{The ranking holds within each institution. AUC on each source's items, either re-scoring the pooled out-of-fold predictions (Re-scored) or training and cross-validating every model on that source alone (Within). CIs and paired differences: Supplementary Tables~S2 and~S3. Bold: best per column.}
\label{tab:within-site}
\footnotesize
\setlength{\tabcolsep}{4pt}
\begin{tabular}{@{}lcccc@{}}
\toprule
& \multicolumn{2}{c}{JBNUH (44 participants)} & \multicolumn{2}{c}{PNUH (8 participants)} \\
\cmidrule(lr){2-3}\cmidrule(lr){4-5}
Representation & Re-scored & Within & Re-scored & Within \\
\midrule
Log-mel CNN--BiLSTM & 0.692 & 0.701 & 0.654 & 0.671 \\
AST & 0.625 & 0.639 & 0.637 & 0.645 \\
XLS-R 300M & 0.712 & 0.703 & 0.705 & 0.696 \\
HuBERT-large & 0.761 & 0.780 & 0.869 & 0.882 \\
WavLM-large & 0.780 & 0.792 & 0.848 & 0.860 \\
wav2vec~2.0 (Korean ASR) & 0.794 & 0.799 & 0.949 & 0.951 \\
Whisper-small & 0.820 & 0.801 & 0.952 & 0.951 \\
Whisper-medium & \textbf{0.840} & \textbf{0.825} & 0.965 & 0.966 \\
Whisper-large-v3 & 0.828 & 0.823 & \textbf{0.971} & \textbf{0.972} \\
\midrule
Combined vector (MLP) & 0.794 & 0.800 & 0.950 & 0.947 \\
\bottomrule
\end{tabular}
\end{table}

Training within a single institution gave the same picture (Table~\ref{tab:within-site}, \emph{Within} columns). With every MLP trained and cross-validated on one source's participants only, AST (0.639), XLS-R (0.703), and the CNN--BiLSTM (0.701) again trailed the other encoders within JBNUH by 0.077 or more. The gap between the stronger self-supervised encoders and the speech-recognition encoders narrowed there (WavLM 0.792, Korean wav2vec~2.0 0.799), and only Whisper-medium and Whisper-large-v3 were significantly above the combined-vector MLP (0.825 and 0.823; $+0.024$, $p=0.015$, and $+0.023$, $p=0.019$). Within PNUH the three tiers stayed clearly separated, from AST (0.645) to Whisper-large-v3 (0.972).

\subsection{Effect of End-to-End Fine-Tuning}
\label{sec:finetune}

End-to-end fine-tuning improved every encoder without changing the ordering (Supplementary Table~S4): XLS-R gained most ($+0.075$, to 0.879), AST $+0.041$ (to 0.803) and the Korean ASR model only $+0.007$ (to 0.948). Fine-tuned XLS-R remained 0.062 below the combined-vector MLP (95\% CI $-0.080$ to $-0.040$), and fine-tuned AST only matched the from-scratch CNN--BiLSTM (0.794). The held-out participants reproduced this ranking (0.947, 0.856, and 0.779).

\subsection{Layer Selection and Matched Checkpoints}
\label{sec:layerwise}

Reading each encoder from its best layer narrowed the gap between objectives but did not close it (Table~\ref{tab:matched}). The final layer understated the self-supervised encoders: with the layer chosen inside each training fold, XLSR-53 rose from 0.806 to 0.869 and XLS-R 300M from 0.804 to 0.881, while WavLM changed little (0.888 to 0.895). For every speech-recognition encoder the selected layers lay in the top quarter of the network, mostly the final layer, and best-layer AUC equalled final-layer AUC within 0.004. At their best layers the self-supervised encoders reached 0.87--0.90 and the speech-recognition encoders 0.93--0.95; the Korean ASR model was 0.047 above WavLM (95\% CI 0.026--0.065) and Whisper-medium 0.057 above it (both $p=0.001$). The held-out participants agreed (best-layer AUC 0.85--0.88 against 0.94--0.96).

The matched pairs isolate speech-recognition training from model choice (Table~\ref{tab:matched}, lower rows). In each pair, supervised Korean training of the same checkpoint raised AUC: by 0.135 (XLSR-53 to Korean ASR), 0.146 (XLS-R 300M to Korean ASR) and 0.134 (XLS-R 300M to Korean phones) at the final layer, and by 0.072 (95\% CI 0.046--0.098), 0.069 (0.042--0.092) and 0.053 (0.027--0.073) best layer against best layer (all $p=0.001$). About half of the final-layer gap is therefore a matter of where the information sits, and half remains when each model is read where it is strongest. A phone-level objective was not better than a syllable-level one (0.934 vs.\ 0.950).

\begin{figure}[htbp]
\centering
\includegraphics[width=\textwidth]{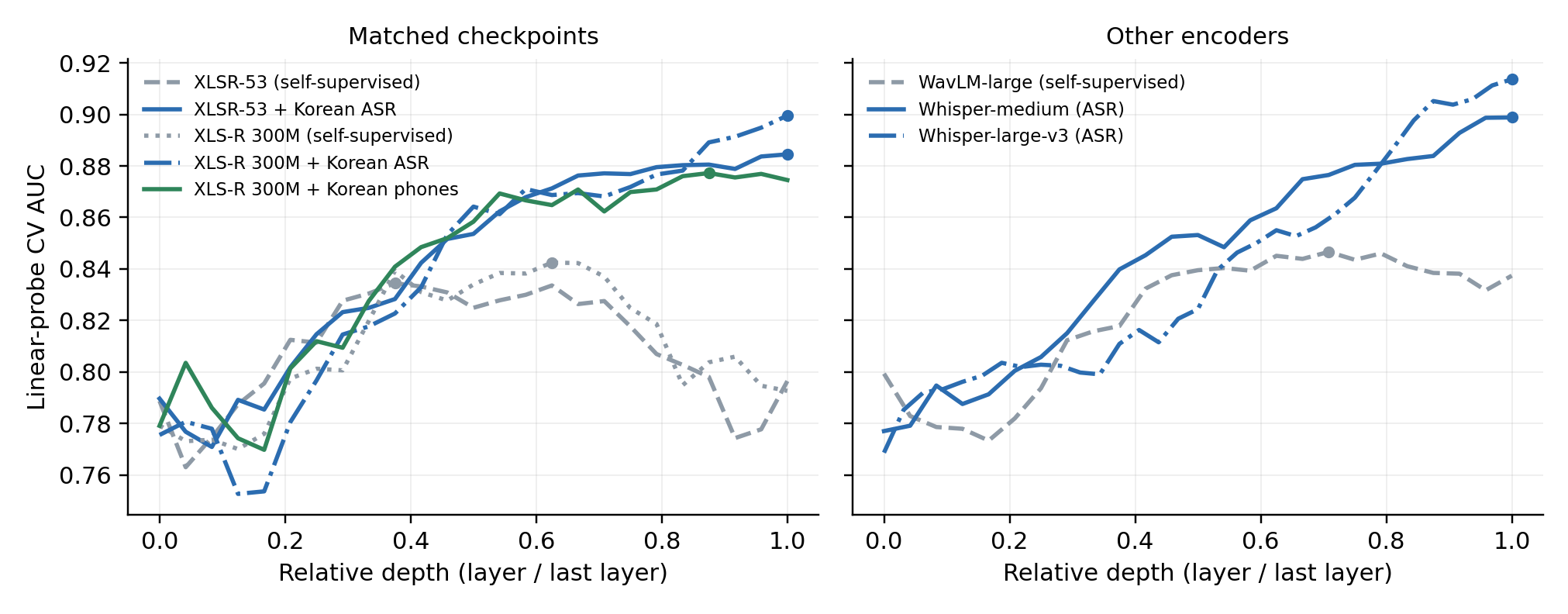}
\caption{Matched checkpoints agree in the lower layers and diverge in the upper ones. Linear-probe cross-validated AUC for each hidden layer, against relative depth. Left: the three matched pairs (grey: self-supervised parent; blue and green: the same checkpoint after Korean speech-recognition or phone training). Right: WavLM and the two larger Whisper encoders. Dots: best layer.}
\label{fig:layerwise}
\end{figure}

The probes show where the two kinds of model differ (Figure~\ref{fig:layerwise}). Each pair agreed in the lower layers, up to about 40\% of depth. Above that, the self-supervised models peaked at 38--71\% of their depth and declined toward the output, whereas the speech-recognition models kept rising to or near the final layer, the part that ASR fine-tuning reorganizes toward phonetic content \citep{pasad2021layer}. Averaging all hidden layers helped the two XLS-R-family self-supervised models (XLS-R $+0.039$, XLSR-53 $+0.003$), left WavLM unchanged, and hurt every speech-recognition encoder, by 0.013 for wav2vec~2.0 and by 0.045 for Whisper-large-v3 (Supplementary Sections~S3 and~S10).

\begin{table}[htbp]
\centering
\caption{Best-layer reading narrows the gap, and the same checkpoint gains from speech-recognition training. Cross-validated AUC from the final layer, the mean over layers, and the layer selected inside each training fold (Best); within-speaker AUC and held-out AUC use the selected layer. Lower rows: matched pairs, trained minus self-supervised parent, paired participant bootstrap (all $p=0.001$). Per-fold layers, CIs and held-out values for every condition: Supplementary Tables~S13 and~S14.}
\label{tab:matched}
\footnotesize
\setlength{\tabcolsep}{4pt}
\begin{tabular}{@{}lccccc@{}}
\toprule
Encoder (training) & Final & Mean & Best & Within-speaker & Held-out \\
\midrule
\multicolumn{6}{@{}l}{\emph{Self-supervised}} \\
\quad XLSR-53 & 0.806 & 0.809 & 0.869 & 0.748 & 0.849 \\
\quad XLS-R 300M & 0.804 & 0.843 & 0.881 & 0.770 & 0.864 \\
\quad WavLM-large & 0.888 & 0.889 & 0.895 & 0.777 & 0.884 \\
\multicolumn{6}{@{}l}{\emph{Speech recognition}} \\
\quad XLSR-53 + Korean ASR & 0.941 & 0.928 & 0.941 & 0.795 & 0.946 \\
\quad XLS-R 300M + Korean ASR & 0.950 & 0.933 & 0.950 & 0.823 & 0.951 \\
\quad XLS-R 300M + Korean phones & 0.938 & 0.911 & 0.934 & 0.810 & 0.936 \\
\quad Whisper-medium & 0.953 & 0.926 & 0.951 & \textbf{0.843} & 0.947 \\
\quad Whisper-large-v3 & \textbf{0.955} & 0.910 & \textbf{0.953} & 0.834 & \textbf{0.960} \\
\midrule
\multicolumn{6}{@{}l}{\emph{Matched pairs: gain from supervised Korean training}} \\
\quad XLSR-53 $\to$ Korean ASR & $+0.135$ & $+0.119$ & $+0.072$ & $+0.048$ & \\
\quad XLS-R 300M $\to$ Korean ASR & $+0.146$ & $+0.091$ & $+0.069$ & $+0.053$ & \\
\quad XLS-R 300M $\to$ Korean phones & $+0.134$ & $+0.068$ & $+0.053$ & $+0.040$ & \\
\bottomrule
\end{tabular}
\end{table}

\subsection{Speaker and Target Controls}
\label{sec:controls}

Within each speaker the AUCs were lower but the ranking held (Supplementary Section~S11). Scored inside each of the 51 participants with both classes and averaged with equal weights, the CNN--BiLSTM reached 0.612 (95\% CI 0.582--0.641), AST 0.602, XLS-R 0.692, HuBERT 0.747, WavLM 0.785, the Korean ASR model 0.794, and the Whisper encoders 0.820--0.846; Whisper-medium was above every other model ($p\leq0.01$) except Whisper-large-v3 ($p=0.09$). The drop of 0.10--0.18 from the pooled AUC measures how much of the pooled value comes from separating speakers of different severity. Every matched-pair gain held within speakers ($+0.040$ to $+0.053$ at the best layer, all $p=0.001$; Table~\ref{tab:matched}). Requiring at least five items of each class (44 participants) changed no value by more than 0.025.

The audio carried far more than the identity of the target (Table~\ref{tab:target}). Target information alone, which encodes how often each of the 60 targets is misproduced, reached AUC 0.725, and the Whisper-medium embedding 0.953, a difference of $+0.228$ (95\% CI 0.208--0.247). Within a target, where target difficulty cannot help, the audio models kept most of their discrimination (0.912 for Whisper-medium against 0.744 for XLS-R). Adding target information to the audio raised AUC by 0.012--0.015 for the speech-recognition encoders and by 0.084 for XLS-R, so the speech-recognition embeddings already carried most of it. On targets withheld from training, every audio model lost ground, to 0.787 for Whisper-medium, 0.747 for the Korean ASR model and 0.711 for XLS-R, while target phonemes alone fell to chance (0.533). The ranking held (Whisper-medium minus XLS-R $+0.076$, 95\% CI 0.044--0.099), but the drop shows that part of the in-vocabulary performance depends on having heard other speakers produce the same target. Paired differences are given in Supplementary Section~S12.

\begin{table}[htbp]
\centering
\caption{The audio carries far more than target difficulty. Same folds, label and MLP throughout; pooled out-of-fold AUC. Audio: frozen final-layer embedding only. + target: embedding plus target information (one-hot target identity and target phoneme counts). Within-target: AUC inside each of the 60 targets, averaged. Unseen targets: each item scored by a model trained only on other participants' productions of other targets; the identity one-hot is undefined there, so target information is reduced to phoneme counts. CIs and paired differences: Supplementary Table~S15 and Section~S12.}
\label{tab:target}
\footnotesize
\setlength{\tabcolsep}{4pt}
\begin{tabular}{@{}lccccc@{}}
\toprule
& \multicolumn{3}{c}{Seen targets (CV)} & \multicolumn{2}{c}{Unseen targets} \\
\cmidrule(lr){2-4}\cmidrule(lr){5-6}
Encoder & Audio & + target & Within-target & Audio & + target \\
\midrule
Target information only & 0.725 & -- & -- & 0.533 & -- \\
XLS-R 300M & 0.804 & 0.888 & 0.744 & 0.711 & 0.736 \\
XLSR-53 + Korean ASR & 0.941 & 0.957 & 0.897 & 0.747 & 0.757 \\
Whisper-medium & \textbf{0.953} & \textbf{0.965} & \textbf{0.912} & \textbf{0.787} & \textbf{0.802} \\
\bottomrule
\end{tabular}
\end{table}

\subsection{Learning Curves}
\label{sec:learning-curve}

The advantage did not shrink as training participants were added (Supplementary Figure~S6 and Table~S7). On identical subsamples, the combined-vector MLP outperformed the CNN--BiLSTM in all 36 paired comparisons; the gap widened from 0.06 at $N=5$ to about 0.16 at $N=20$ and held through $N=41$, with the curves flattening near 0.94 and 0.78. Individual 5-participant subsamples were unstable (MLP AUC 0.46 to 0.81).

\subsection{Comparison with the Transcription Route}
\label{sec:asr-route}

On participants unseen by both systems, classifiers on frozen speech-recognition encoders reached numerically higher item-level AUC than the clinically fine-tuned recognizer, which ranked participants about as well as the best of them (Table~\ref{tab:asr-route}). On these 9 test-partition participants, PCC computed from the clinically fine-tuned recognizer's transcripts agreed with human-VT PCC on 78.1\% of items (mean absolute difference 8.4 PCC points; item-level Pearson $r=0.64$) and closely at the participant level (Pearson $r=0.97$, mean bias $+1.5$ points). As an item-level severity score it reached AUC 0.822 (Table~\ref{tab:asr-route}). The frozen speech-recognition encoders with an MLP reached 0.862--0.890, all numerically higher. Only Whisper-large-v3 was significantly higher ($+0.064$, 95\% CI $+0.003$ to $+0.251$, $p=0.035$), and with nine comparisons on 9 participants that one result should not be leaned on. The intervals are wide, and the data establish neither superiority nor equivalence. The from-scratch CNN--BiLSTM (0.721) and AST (0.670) fell below the transcription route, AST significantly so. Ranking participants by mean score, the transcription route tracked human PCC (Spearman $\rho=-0.75$) as closely as the best direct classifier (Whisper-medium, $-0.77$) and more closely than the rest ($-0.40$ to $-0.68$).

The two routes made different errors. Averaging the percentile ranks of the recognizer's score and a direct classifier's score, with nothing fitted, raised item-level AUC to 0.896--0.912 for every speech-recognition encoder and for the combined vector. This was above the transcription route alone in every case ($+0.074$ to $+0.090$, all $p\leq0.002$), and above the direct classifier alone by $+0.021$ to $+0.041$, a gain whose intervals all included zero. Participant-level ranking did not improve consistently ($\rho$ from $-0.60$ to $-0.73$).

\begin{table}[htbp]
\centering
\caption{Direct classifiers on speech-recognition encoders reach numerically higher item-level AUC than the transcription route. Both routes on the 9 test-partition participants (1,244 items, 144 high-error). Transcription route: PCC from the clinically fine-tuned Jamo-CTC recognizer's transcripts \citep{ADITI2027102041}, used directly as the score. Direct route: out-of-fold predictions of a frozen encoder with an MLP (the CNN--BiLSTM is trained end to end). $\Delta$, $p$: paired participant-bootstrap difference from the transcription route. $\rho$: Spearman correlation of participant mean score with participant mean human PCC.}
\label{tab:asr-route}
\footnotesize
\setlength{\tabcolsep}{3pt}
\begin{tabular}{@{}lcccc@{}}
\toprule
Route / representation & AUC [95\% CI] & $\Delta$ [95\% CI] & $p$ & $\rho$ \\
\midrule
Transcription route & 0.822 [0.631, 0.884] & -- & -- & $-0.75$ \\
\midrule
\multicolumn{5}{@{}l}{\emph{Direct classification}} \\
\quad Whisper-large-v3 & 0.887 [0.855, 0.910] & $+0.064$ [$+0.003$, $+0.251$] & 0.035 & $-0.50$ \\
\quad Whisper-medium & \textbf{0.890} [0.871, 0.908] & $+0.068$ [$-0.002$, $+0.253$] & 0.064 & $\mathbf{-0.77}$ \\
\quad Whisper-small & 0.868 [0.844, 0.907] & $+0.046$ [$-0.030$, $+0.252$] & 0.32 & $-0.55$ \\
\quad wav2vec~2.0 (Korean) & 0.862 [0.826, 0.907] & $+0.040$ [$-0.046$, $+0.244$] & 0.45 & $-0.68$ \\
\quad Combined vector & 0.857 [0.824, 0.896] & $+0.035$ [$-0.050$, $+0.238$] & 0.50 & $-0.57$ \\
\quad WavLM-large & 0.815 [0.783, 0.860] & $-0.007$ [$-0.090$, $+0.212$] & 0.96 & $-0.50$ \\
\quad XLS-R 300M & 0.774 [0.683, 0.811] & $-0.048$ [$-0.110$, $+0.080$] & 0.38 & $-0.47$ \\
\quad Log-mel CNN--BiLSTM & 0.721 [0.598, 0.777] & $-0.101$ [$-0.173$, $+0.018$] & 0.08 & $-0.40$ \\
\quad AST & 0.670 [0.529, 0.712] & $-0.152$ [$-0.207$, $-0.071$] & 0.001 & $-0.48$ \\
\bottomrule
\end{tabular}
\end{table}

\subsection{Cross-Institution Transfer}
\label{sec:cross-institution}

Transfer between sources was poor (Supplementary Table~S5). The combined-vector MLP trained on the 8 PNUH participants reached 0.703 on JBNUH, and trained on the 44 JBNUH participants only 0.545 on PNUH, against within-source values of 0.800 and 0.947. The Whisper encoders transferred better in the harder direction (0.629--0.630 from JBNUH to PNUH; 0.710--0.719 in reverse), and the CNN--BiLSTM no better than the combined vector (0.569 and 0.576). Z-scoring features within each source changed transfer by at most 0.02, and within each participant it helped one direction by 0.01--0.04 and hurt the other by 0.04--0.11. The sources differ sharply in severity (60\% vs.\ 11\% high-error items; Table~\ref{tab:dataset}), and capping PNUH participants at 180 items each lowered PNUH's cross-validated AUC from 0.950 to $0.854 \pm 0.012$ (five repeats; JBNUH unchanged at $0.786 \pm 0.006$), so item volume explains part of PNUH's advantage, but not all of it.

\subsection{Secondary Analyses}
\label{sec:secondary}

The secondary analyses support the main comparison and are reported in full in the Supplementary Material. The spectrogram model is not a weaker copy of the embedding model: at a 0.5 threshold it was correct on 808 items (5.0\%) that the combined-vector MLP missed (item-level McNemar $p<0.001$, which ignores clustering; \citealp{mcnemar1947note}), although fusion did not exploit this (Section~S5). Within the combined vector, the wav2vec~2.0 embedding carried all of the signal (0.941 alone; Praat and MFCC together 0.753), and a Morlet wavelet feature was the weakest block tested (0.709; Section~S6). The headline AUC was unchanged at the bottom quartile, which falls on the same PCC value as the tertile, and lower at the bottom decile (0.863) and median split (0.846; Section~S7). Participant mean predicted risk tracked participant mean PCC (Spearman $\rho=-0.78$ for the MLP and $-0.68$ for the CNN--BiLSTM); Platt recalibration \citep{platt1999probabilistic} raised the held-out calibration slope from 0.29 to 1.11 (Section~S8).

\subsection{Mel-Spectrogram Examples and Saliency}
\label{sec:gradcam-results}

\begin{figure}[htbp]
\centering
\includegraphics[width=\textwidth]{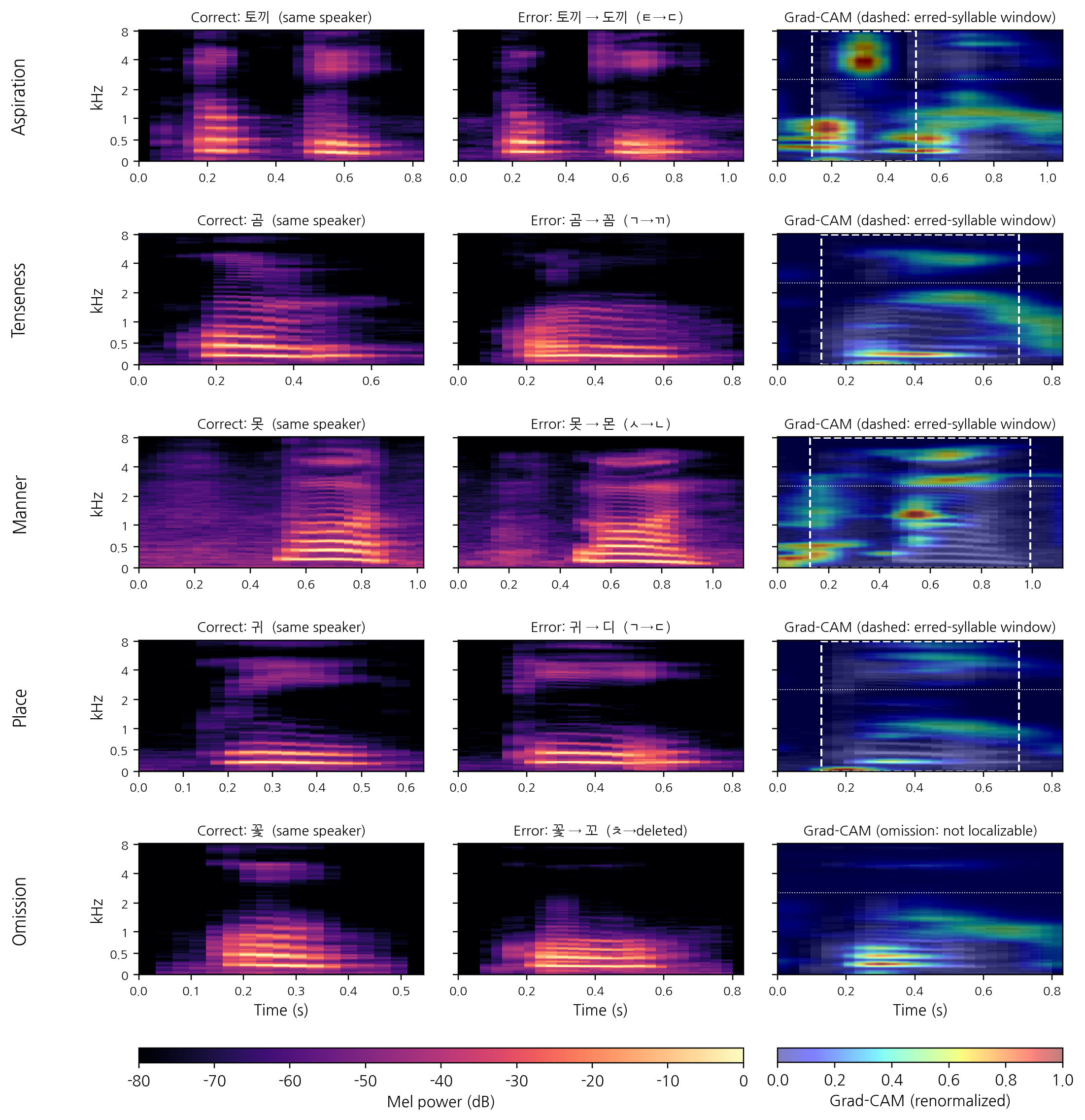}
\caption{Log-mel spectrograms of correct (left) and erred (middle) productions of the same word by the same speaker, with Grad-CAM for the erred production (right; all-data model), one row per error category. Each panel is cropped to the active-speech region plus 4 frames; examples were chosen automatically as the shortest single-error words with a same-speaker correct production and speech at least 8 frames from both clip edges. Saliency is renormalized within the displayed region after the edge-artifact trim. Dashed boxes: erred-syllable window; dotted line: 2.53~kHz. Individual maps are illustrative only; see Table~\ref{tab:robustness}.}
\label{fig:mel-examples}
\end{figure}

Grad-CAM on the all-data model points to aspiration noise, but this effect does not survive out-of-fold models or occlusion. Figure~\ref{fig:mel-examples} shows, for each error category, a correct and an erred production of the same word by the same speaker, with Grad-CAM for the erred production. The contrasts are visible directly: aspiration noise at 2--5~kHz in correct \kr{토끼} is absent when it is produced as \kr{도끼}, with the strongest saliency near 4~kHz; \kr{곰}$\to$\kr{꼼} has an abrupt tense onset; in \kr{못}$\to$\kr{몬} nasal murmur replaces the fricative coda; \kr{귀}$\to$\kr{디} changes the burst and second-formant transition; and \kr{꽃}$\to$\kr{꼬} loses the coda's frication.

Across all 2,924 localizable items with non-zero saliency, saliency was concentrated below 1~kHz for every category, but aspiration errors retained more saliency above 2.5~kHz than a label-shuffle null (0.406 vs.\ 0.315; Holm $p=0.002$; participant-bootstrap difference $+0.094$, 95\% CI 0.035--0.146). Tenseness errors retained less (Holm $p=0.008$), consistent with Korean tense stops being distinguished from their lax and aspirated counterparts by voice-onset time and the phonation of the following vowel rather than by high-frequency noise \citep{cho2002acoustic}. Place and manner did not differ from the null (Supplementary Section~S9).

The robustness checks (Table~\ref{tab:robustness}) weaken this result considerably. Under model randomization the aspiration effect vanished ($p=0.99$), so it does reflect learned weights rather than input structure alone. When each item was explained by a fold model that had never seen its participant, the aspiration difference shrank to $+0.062$ and was no longer significant (Holm $p=0.19$; participant bootstrap $p=0.075$), and occlusion showed no aspiration effect with either the all-data or the fold models. The tenseness effect also failed to replicate, and randomly initialized weights produced a spurious tenseness difference in the opposite direction (Holm $p=0.046$). We therefore treat the aspiration finding as a hypothesis supported by the all-data model's gradients. It is not established evidence that the spectrogram model's decisions depend on aspiration noise.

\begin{table}[htbp]
\centering
\caption{The aspiration effect does not survive out-of-fold models or occlusion. Difference: aspiration minus all other items in high-frequency retention, with participant-bootstrap CI. $p$: permutation test, Holm-corrected across four categories.}
\label{tab:robustness}
\footnotesize
\setlength{\tabcolsep}{4pt}
\begin{tabular}{@{}llrll@{}}
\toprule
Model & Attribution & $n$ & Difference [95\% CI] & $p_{\mathrm{Holm}}$ \\
\midrule
All-data model & Grad-CAM & 85 & $+0.094$ [$+0.035$, $+0.146$] & 0.002 \\
Random weights & Grad-CAM & 61 & $-0.001$ [$-0.041$, $+0.047$] & 1.00 \\
Out-of-fold models & Grad-CAM & 82 & $+0.062$ [$-0.007$, $+0.128$] & 0.19 \\
All-data model & Occlusion & 84 & $+0.012$ [$-0.027$, $+0.052$] & 1.00 \\
Out-of-fold models & Occlusion & 84 & $+0.030$ [$-0.053$, $+0.112$] & 0.35 \\
\bottomrule
\end{tabular}
\end{table}

\section{Discussion}

\subsection{The Pretraining Objective Shapes Performance}

Lack of pretraining does not explain why the mel-spectrogram models fell behind, and neither does the input representation. The pretraining \emph{objective} matters more. A spectrogram transformer pretrained on about two million AudioSet clips matched, but did not beat, a network trained from scratch on our 16,214 items. Self-supervised encoders reached 0.87--0.90 from their best layer, and only speech-recognition encoders, Korean-specific and multilingual alike, reached 0.94; scale mattered far less (Whisper-large-v3 gained 0.011 over Whisper-small). The matched pairs make the comparison closer to a controlled one. Starting from the same weights, supervised Korean training added 0.05--0.07 AUC best layer against best layer, within speakers as well as pooled, and did so for two different parents and for both a syllable-level and a phone-level objective. Final-layer pooling had exaggerated the gap, roughly doubling it, but it did not create it. These pairs do not separate the objective from the Korean audio that supervised training adds, and the public encoders still differ in data and size, so we read the evidence as showing that speech-recognition training, rather than the input representation or pretraining as such, is associated with the gain, not that the objective alone determines it. This complements our previous transcription study \citep{ADITI2027102041}, in which clinical fine-tuning put a Korean wav2vec~2.0 recognizer 5.9 points ahead of Whisper-large-v3 in UTAP1-PCC: recognizing exactly what a patient produced required clinical adaptation, whereas for item-level severity classification a general speech-recognition objective was already sufficient.

The layer-wise probes suggest why. Each matched pair carries similar severity information in its lower layers and diverges in the top layers, where ASR fine-tuning concentrates phonetic content \citep{pasad2021layer}. The severity label is PCC, a count of consonants produced as the wrong phoneme, so a representation organized around phoneme identity is aligned with the label by construction. The best way to state our hypothesis is therefore as alignment between the pretraining objective and the clinical target: when the target is phoneme accuracy, an objective that organizes the encoder around phonemes helps. The same reasoning sets a boundary on the result. For labels defined by voice quality rather than phoneme accuracy (for example, clinician-rated GRBAS; \citealp{hirano1981grbas}), the ranking could differ, and we did not test that.

\subsection{What the Classifier Detects}

Two controls ask whether the classifier detects errors or recognizes who is speaking and which word is hard. Within a single speaker, where speaker identity and overall severity are constant, the speech-recognition encoders still separated high-error from other productions at AUC 0.79--0.85, and the ranking of representations was unchanged. The pooled AUCs, 0.10--0.18 higher, partly reflect differences in severity between speakers, and the within-speaker values are the better guide to how well a model finds errors in one patient's recording. Target difficulty explains even less. Knowing only which of the 60 targets was produced gave 0.725, the audio added 0.22, and within a single target the two speech-recognition encoders tested kept AUC above 0.89. The unseen-target result is the real limit. On words and sentences withheld from training, AUC fell to 0.75--0.79 for the two speech-recognition encoders tested, so part of the in-vocabulary performance depends on having heard other speakers produce the same target. For a fixed test such as U-TAP, whose stimuli never change, the in-vocabulary estimate is the relevant one; for new stimuli, the unseen-target estimate is.

\subsection{Classification versus Transcription}

On participants neither system had seen, classifiers on public speech-recognition encoders were all numerically ahead of our clinically fine-tuned recognizer \citep{ADITI2027102041} in item-level AUC, although only one difference was significant. The recognizer took 17,020 clinical utterances with Jamo-level transcriptions to build; the classifier needed only a binary item label, close to what clinicians already record when scoring U-TAP, and a public checkpoint. It is not a replacement. Ranked by participant mean, the transcription route tracked human PCC as closely as the best classifier ($\rho=-0.75$ against $-0.77$), only a transcript names the phoneme produced and the process it reflects, and averaging the two routes' ranks raised AUC to 0.90--0.91. We would use a direct classifier for screening where no clinical recognizer exists, add it to the recognizer where one does, and use transcription when errors must be named. With 9 test participants from one institution, this is a first estimate, not a demonstration of equivalence.

\subsection{The Spectrogram Network}

The gap is not a small-sample artifact: it held at about 0.16 AUC from 20 to 41 training participants while the spectrogram network plateaued near 0.78, and its unregularized version overfit severely (training loss about 0.01). It was correct on 5\% of items the embedding model missed, although fusion could not use this. Its time--frequency layout can be read against the acoustic landmarks clinicians inspect (Figure~\ref{fig:mel-examples}), but our results show how easily that advantage is overstated: the aspiration effect passed model randomization and multiple-comparison correction, yet with out-of-fold models it became a non-significant trend, and occlusion showed nothing. Saliency should be checked with out-of-sample models and a second attribution method before it is interpreted clinically.

\subsection{Generalization Across Institutions}
\label{sec:discussion-subgroup}

Transfer across institutions is the main barrier to clinical use. A model trained on JBNUH, where only 11\% of items are high-error, reached 0.545--0.630 on PNUH, where 60\% are, and the reverse transfer reached 0.703--0.719. Within-source performance was much higher, so each model learned a boundary tied to its own source's severity distribution, recording conditions, or both. Feature normalization did not repair transfer, which points to the severity difference rather than a simple channel shift. Between-source differences inflate the pooled AUCs but do not explain the comparison between representations: the ranking was the same within each institution, whether pooled predictions were re-scored or models were trained on one source alone (Table~\ref{tab:within-site}). The best single-site estimate for a JBNUH-like clinic is therefore the within-JBNUH cross-validated AUC of 0.80--0.83, not the pooled 0.94. Showing that the approach generalizes will require an unseen institution with a comparable severity range. We did not have one, and it is the most important next step. Within the data we had, participant mean risk tracked PCC ($\rho=-0.64$ within JBNUH) and recalibrated probabilities were usable (Supplementary Section~S8).

\subsection{Limitations}

The held-out set has only 11 participants, so its intervals are wide (headline 95\% CI 0.773--0.964). The comparison with the transcription route was limited to the 9 participants the recognizer had not seen, all from one institution, and cannot establish equivalence. Each item's label rests on a single transcriber's VT, and no inter-rater reliability data were available. Only two clinical sources were available, both Korean, and transfer between them was poor. Fine-tuning used a single fixed recipe. The matched pairs hold the initial checkpoint fixed but not the training audio: supervised training also exposed each model to Korean speech, and a parent continued on the same audio without labels, which would separate the objective from the language exposure, was not available. The advantage of ASR-trained encoders may also be specific to a phoneme-accuracy label, and it shrank on targets the classifier had not been trained on. The label is item-level; participant-level severity was examined only by aggregating item predictions, and diagnostic categories were not available for analysis. Saliency was localized only at the syllable level, and omissions could not be localized.

\section{Conclusions}

With 52 participants, item-level severity classification of Korean articulation disorders depended more on the pretraining objective than on the input representation. Spectrogram models stayed near 0.76--0.79 AUC, self-supervised encoders reached 0.87--0.90 from their best layer, and speech-recognition encoders 0.94--0.96; from the same checkpoint, Korean speech-recognition training added 0.05--0.07. The ordering held within each institution and speaker, on unseen participants and targets, and after fine-tuning. Poor transfer across institutions, lower performance on unseen targets and the failure of the Grad-CAM aspiration effect under stricter checks temper this. For small clinical corpora scored by phoneme accuracy, we recommend a speech-recognition encoder as the default for screening, transcription where errors must be named, and validation at a new site before clinical use.

\section*{CRediT authorship contribution statement}

\textbf{Aditi:} Conceptualization, Methodology, Software, Validation, Formal analysis, Data curation, Writing -- original draft, Writing -- review \& editing.
\textbf{Yeoreum Jung:} Conceptualization, Validation, Writing -- review \& editing.

\section*{Acknowledgements}

We thank the speech-language pathologists at Jeonbuk National University Hospital and Pusan National University Hospital for reviewing the clinical interpretation of error categories and severity labels.

\section*{Declaration of competing interest}

The authors are affiliated with Braindeck Inc., which develops speech-assessment technology. The authors declare no other competing interests.

\section*{Funding}

This research did not receive any specific grant from funding agencies in the public, commercial, or not-for-profit sectors.

\section*{Ethics statement}

This study was conducted in accordance with the Declaration of Helsinki and approved by an institutional review board. Informed consent was obtained from all participants, or from their legal guardians in the case of pediatric participants, before recording.

\section*{Data availability}

The clinical speech recordings analyzed in this study contain identifiable pediatric health information and are not publicly available due to participant privacy and institutional data-sharing restrictions. De-identified derived features may be made available by the corresponding author upon reasonable request and execution of an appropriate data use agreement. The analysis code is available from the corresponding author upon reasonable request.

\section*{Declaration of generative AI and AI-assisted technologies in the writing process}

During the preparation of this work the authors used an AI tool to refine the manuscript. After using this tool, the authors reviewed and edited the content as needed and take full responsibility for the content of the published article.

\setlength{\bibsep}{1pt}
\renewcommand{\bibfont}{\small}
\bibliographystyle{elsarticle-harv}
\bibliography{references}

\end{document}